\PassOptionsToPackage{unicode}{hyperref}
\PassOptionsToPackage{hyphens}{url}
\PassOptionsToPackage{dvipsnames,svgnames,x11names}{xcolor}
\documentclass[
  12pt]{article}

\usepackage{amsmath,amssymb}
\usepackage{iftex}
\ifPDFTeX
  \usepackage[T1]{fontenc}
  \usepackage[utf8]{inputenc}
  \usepackage{textcomp}
\else
  \usepackage{unicode-math}
  \defaultfontfeatures{Scale=MatchLowercase}
  \defaultfontfeatures[\rmfamily]{Ligatures=TeX,Scale=1}
\fi
\usepackage{lmodern}
\ifPDFTeX\else
\fi
\IfFileExists{upquote.sty}{\usepackage{upquote}}{}
\IfFileExists{microtype.sty}{%
  \usepackage[]{microtype}
  \UseMicrotypeSet[protrusion]{basicmath}
}{}
\makeatletter
\@ifundefined{KOMAClassName}{%
  \IfFileExists{parskip.sty}{%
    \usepackage{parskip}
  }{%
    \setlength{\parindent}{0pt}
    \setlength{\parskip}{6pt plus 2pt minus 1pt}}
}{%
  \KOMAoptions{parskip=half}}
\makeatother
\usepackage{xcolor}
\usepackage{colortbl}
\usepackage{pifont}
\definecolor{twinsrow}{HTML}{E6EEF7}

\makeatletter
\ifx\paragraph\undefined\else
  \let\oldparagraph\paragraph
  \renewcommand{\paragraph}{
    \@ifstar
      \xxxParagraphStar
      \xxxParagraphNoStar
  }
  \newcommand{\xxxParagraphStar}[1]{\oldparagraph*{#1}\mbox{}}
  \newcommand{\xxxParagraphNoStar}[1]{\oldparagraph{#1}\mbox{}}
\fi
\ifx\subparagraph\undefined\else
  \let\oldsubparagraph\subparagraph
  \renewcommand{\subparagraph}{
    \@ifstar
      \xxxSubParagraphStar
      \xxxSubParagraphNoStar
  }
  \newcommand{\xxxSubParagraphStar}[1]{\oldsubparagraph*{#1}\mbox{}}
  \newcommand{\xxxSubParagraphNoStar}[1]{\oldsubparagraph{#1}\mbox{}}
\fi
\makeatother

\usepackage{longtable,booktabs,array}
\usepackage{calc}
\usepackage{etoolbox}
\makeatletter
\patchcmd\longtable{\par}{\if@noskipsec\mbox{}\fi\par}{}{}
\makeatother
\IfFileExists{footnotehyper.sty}{\usepackage{footnotehyper}}{\usepackage{footnote}}
\makesavenoteenv{longtable}
\usepackage{graphicx}
\makeatletter
\def\maxwidth{\ifdim\Gin@nat@width>\linewidth\linewidth\else\Gin@nat@width\fi}
\def\maxheight{\ifdim\Gin@nat@height>\textheight\textheight\else\Gin@nat@height\fi}
\makeatother
\setkeys{Gin}{width=\maxwidth,height=\maxheight,keepaspectratio}
\makeatletter
\def\fps@figure{htbp}
\makeatother

\makeatletter
\@ifpackageloaded{caption}{}{\usepackage{caption}}
\AtBeginDocument{%
\ifdefined\contentsname
  \renewcommand*\contentsname{Table of contents}
\else
  \newcommand\contentsname{Table of contents}
\fi
\ifdefined\listfigurename
  \renewcommand*\listfigurename{List of Figures}
\else
  \newcommand\listfigurename{List of Figures}
\fi
\ifdefined\listtablename
  \renewcommand*\listtablename{List of Tables}
\else
  \newcommand\listtablename{List of Tables}
\fi
\ifdefined\figurename
  \renewcommand*\figurename{Figure}
\else
  \newcommand\figurename{Figure}
\fi
\ifdefined\tablename
  \renewcommand*\tablename{Table}
\else
  \newcommand\tablename{Table}
\fi
}
\@ifpackageloaded{float}{}{\usepackage{float}}
\floatstyle{ruled}
\@ifundefined{c@chapter}{\newfloat{codelisting}{h}{lop}}{\newfloat{codelisting}{h}{lop}[chapter]}
\floatname{codelisting}{Listing}

\makeatother
\makeatletter
\@ifpackageloaded{caption}{}{\usepackage{caption}}
\@ifpackageloaded{subcaption}{}{\usepackage{subcaption}}
\makeatother

\ifLuaTeX
  \usepackage{selnolig}
\fi
\usepackage[]{natbib}
\usepackage{bookmark}

\IfFileExists{xurl.sty}{\usepackage{xurl}}{}
\hypersetup{
  pdftitle={A Foundation Model for Two-Sample Testing},
  pdfauthor={Guojun Zhu, Chaoqi Wu, Mingshuo Liu, Zexi Cai, Doudou Zhou},
  pdfkeywords={Deep learning; Foundation model; Interpretability; Nonparametric test; Permutation test; Two-sample test},
  colorlinks=true,
  linkcolor={blue},
  filecolor={Maroon},
  citecolor={Blue},
  urlcolor={Blue}}

\let\paragraph\oldparagraph
\let\subparagraph\oldsubparagraph
\usepackage{amsmath,amssymb,amsthm,mathtools}
\usepackage{dsfont}%
\usepackage{bm}
\usepackage{booktabs,multirow,array}
\usepackage{enumitem}
\usepackage[ruled,vlined]{algorithm2e}
\usepackage[capitalise,nameinlink]{cleveref}

\newtheorem{theorem}{Theorem}
\newtheorem{proposition}{Proposition}

\newtheorem{corollary}{Corollary}

\theoremstyle{definition}

\theoremstyle{remark}

\newcommand{\RR}{\mathbb{R}}
\newcommand{\EE}{\mathbb{E}}
\newcommand{\PP}{\mathbb{P}}
\newcommand{\Cov}{\operatorname{Cov}}
\newcommand{\asinh}{\operatorname{asinh}}
\newcommand{\sigmoid}{\operatorname{sigmoid}}
\newcommand{\Lset}{\mathcal{L}_{m}}
\newcommand{\Epi}{\EE_{\ell}}
\newcommand{\Covpi}{\Cov_{\ell}}
\newcommand{\bL}{\bm{L}}
\newcommand{\bZ}{\bm{Z}}
\newcommand{\bR}{\bm{R}}
\newcommand{\bmu}{\bm{\mu}}
\newcommand{\bSigma}{\bm{\Sigma}}
\newcommand{\ind}{\mathds{1}}
\newcommand{\iid}{\stackrel{\mathrm{iid}}{\sim}}

\renewcommand{\harvardurl}[1]{\url{#1}}

\def\titlefull{A Foundation Model for Two-Sample Testing}

\begin{document}

\def\spacingset#1{\renewcommand{\baselinestretch}%
{#1}\small\normalsize} \spacingset{1}

{
  \title{\bf \titlefull}
  \author{\fontsize{13}{16}\selectfont Guojun Zhu$^{1,2}$, Chaoqi Wu$^{3}$, Mingshuo Liu$^{4}$, Zexi Cai$^{5,*}$ and Doudou Zhou$^{1,*}$\\[6pt]
    \small $^1$Department of Statistics and Data Science, National University of Singapore, Singapore\\
    \small $^2$School of Mathematical Sciences, University of Chinese Academy of Sciences, China\\
    \small $^3$Centre for Biomedical Data Science, Duke-NUS Medical School, Singapore\\
    \small $^4$Department of Biomedical Data Science, Stanford University, USA\\
    \small $^5$Department of Mathematics, University of Macau, Macao SAR\\[6pt]
    \small $^*$Corresponding authors: \texttt{zxcai@um.edu.mo}, \texttt{ddzhou@nus.edu.sg}\\[6pt]
    \small Project page: \url{https://twins-test.github.io}}
  \date{}
  \maketitle
}

\bigskip
\begin{abstract}
The power of a two-sample test depends on how observations are compared. Most existing tests fix this comparison in advance and miss differences it does not capture, or learn it from part of the sample, which leaves fewer observations for the test. They also rarely show how the distributions differ. Both limitations can be addressed with simulated data, whose distributions are known. We therefore pool the two samples of each simulated data set and train a neural network to distinguish the true division of the observations from random ones. We show that the network that does this best gives the permutation test with the highest average power. The resulting foundation model, TWINS (TWo-sample INference with Synthetic pretraining), needs no further training on new data. It uses the whole sample and controls the type I error in finite samples, even if the data differ from the simulated ones. After a rejection, it estimates the type of difference, the variables involved and the size of the difference on a scale from zero to one. On a benchmark with many types of difference, TWINS retains power for all of them and has the highest average power among the tests compared.

\end{abstract}

\noindent%
\vfill

\newpage
\spacingset{1.8}
\captionsetup{font={stretch=1.1},skip=5pt}
\setlength{\textfloatsep}{12pt plus 4pt minus 2pt}\setlength{\floatsep}{10pt plus 3pt minus 2pt}\setlength{\intextsep}{10pt plus 3pt minus 2pt}
\flushbottom
\setlength{\parskip}{1\parskip plus 4pt minus 1.5pt}
\clubpenalty=150 \widowpenalty=150 \displaywidowpenalty=50 \predisplaypenalty=100

\section{Introduction}

Two-sample testing asks whether two samples come from the same distribution. The question arises, for example, when the answers to two versions of a survey question are compared, when biomarkers of patients are compared with those of healthy subjects, or when the recordings of two instruments are to be pooled. Given independent samples $X_1,\dots,X_m \iid P$ and $Y_1,\dots,Y_n \iid Q$ on $\RR^d$, we want to test $H_0:P=Q$ against $H_1:P\neq Q$ and, when $H_0$ is rejected, to describe how $P$ and $Q$ differ. When the difference is expected in the means or in the covariance matrices, there are tests for this purpose, also in high dimension \citep{chen2010two,cai2014two,li2012two,cai2013two}. When little is known about the difference, the usual choice is a nonparametric test, such as a kernel test based on the maximum mean discrepancy (MMD) \citep{gretton2012kernel}, the energy test \citep{szekely2013energy}, an edge-count test on a similarity graph \citep{friedman1979multivariate,chen2017new} or a classifier two-sample test \citep{lopez2016revisiting}. Each of these tests requires a decision about how observations are compared, that is, a kernel and its bandwidth, a distance, a similarity graph or a class of classifiers. This decision largely determines which differences the test can detect.

No fixed comparison is suitable for all differences, since even for goodness of fit any test has high power only in finitely many directions \citep{janssen2000global}. \Cref{tab:intro} gives five examples of differences, the first three based on \citet{zhou2023new} and \citet{cai2026mates}. The energy test and the MMD with a Gaussian kernel have power above $0.8$ against a shift of all coordinates, but at most $0.05$ when the skewness or the tails change and the means and variances do not, because in high dimension they mainly detect differences in marginal means and variances \citep{zhu2021interpoint}. MATES \citep{cai2026mates}, which compares observations through the first four powers of each coordinate, has power $0.38$ and $0.71$ against these two changes, but is much less powerful than both tests against the shift. In the last two examples, only the dependence between the coordinates changes. Five of $30$ coordinates become correlated in the fourth, and three depend on each other in the fifth, although any two are independent. The five existing tests in the table have power at most $0.28$ in both. Such changes matter in practice. For example, investors prefer a positive skewness among returns with the same mean and variance \citep{kraus1976skewness}, and the covariance matrices of gene expression are compared between patients and healthy subjects to find genes related to a disease \citep{cai2013two}.

\begin{table}[!htb]
\centering
\caption{Rejection rates at level $0.05$ with $m=n=50$ and $500$ data sets per column, the largest in bold. The dimension is $d=200$ in the first three columns, $30$ in the fourth and $4$ in the last, and all coordinates have the same marginal distribution under $P$. The distributions are given in Section~D.1.}
\label{tab:intro}
\spacingset{1}
\renewcommand{\arraystretch}{1.25}
\begin{tabular*}{\textwidth}{@{\extracolsep{\fill}}lccccc@{}}
\toprule
Method & Shift & Skewness & Tails & Correlation & Three-way \\
\midrule
MMD \citep{gretton2012kernel} & 0.824 & 0.044 & 0.038 & 0.088 & 0.050 \\
Energy \citep{szekely2013energy} & 0.878 & 0.048 & 0.042 & 0.054 & 0.044 \\
MMDAgg \citep{schrab2023mmd} & 0.824 & 0.064 & 0.140 & 0.142 & 0.102 \\
\begin{tabular}[c]{@{}l@{}}Classifier test with\\TabPFN-3.5 \citep{jaeger2026tabpfn35}\end{tabular} & 0.576 & 0.050 & 0.098 & 0.276 & 0.056 \\
MATES \citep{cai2026mates} & 0.522 & 0.376 & 0.714 & 0.076 & 0.042 \\
\midrule
\textbf{TWINS} & \textbf{0.990} & \textbf{0.982} & \textbf{0.950} & \textbf{0.918} & \textbf{0.950} \\
\bottomrule
\end{tabular*}
\end{table}

The comparison is also difficult to choose from the data. Only the labels, which tell from which sample each observation comes, show which comparison separates $P$ from $Q$, but the same labels are needed for the test. Existing adaptive tests deal with this difficulty in two ways. Some learn a kernel or a classifier from the labels of one part of the sample and test on the rest \citep{liu2020learning}. This leaves fewer observations for the test, and the part used for learning may be too small to reveal the difference. Others keep the whole sample but do not learn from the labels. A permutation test remains valid if the comparison is chosen from the pooled sample without its labels \citep{biggs2023mmdfuse}, but the unlabelled sample does not show which comparison is powerful. These tests therefore combine kernels or transformations that are given in advance \citep{chatterjee2025boosting,santoro2025likelihood}, as MMDAgg \citep{schrab2023mmd} and MATES do. Members of the family that carry no signal, however, reduce the power, and a difference to which no member responds remains undetected, as for MATES in the last two examples of \cref{tab:intro}. A rejection is even more difficult to explain, because the true difference is never observed and the data cannot show whether an explanation is correct.

This difficulty exists only within a single data set. In other data sets, for which $P$ and $Q$ are known, we can use the labels freely to learn which comparison is powerful for which kind of data, and we can compare an explanation with the truth. Such data sets can be simulated in any number, and what is learned from them is useful elsewhere, because the same kinds of difference, such as a shift of a few coordinates or heavier tails, recur across data sets. To train a single neural network on all of them and then apply it to a new one, we need a question that is the same for all two-sample problems. In prediction, this question is what the label of a further observation is, given the labelled ones, and foundation models such as TabPFN \citep{hollmann2025accurate} are trained on it once and need no further fitting.

For testing, we propose to ask which of many possible labellings of the pooled sample is the true one. Specifically, the pooled sample of $N=m+n$ observations is given without its labels, together with many labellings, each of which assigns $m$ observations to the first sample. Under $H_0$, all observations have the same distribution, so all labellings are equally likely given the pooled sample and the true one can only be guessed. If $P\neq Q$, it can be recognised with a higher probability. A network that is trained to recognise the true labelling therefore gives a test, and we show that the best answer on average over the simulated distributions gives the permutation test with the highest average power.

This question differs from those on which networks for testing have been trained. For independence and conditional independence, neural networks have learned from simulated data to classify a whole data set as null or non-null \citep{duong2025amortized,geenens2026deep}. The type I error is then in general controlled only on average over the simulated distributions. Transformers have also been trained to approximate likelihood ratio tests \citep{chaudhry2026implicit}, and networks to obtain the statistic with the best average power for a given simulation model \citep{heinrich2022learning}. In contrast, all candidate labellings in our question belong to the data set at hand, so the level does not depend on the simulated distributions. A foundation model for prediction can serve as the classifier of a two-sample test, and meta two-sample testing \citep{liu2021meta} learns from related tasks how to select a kernel, but the sample is usually split in both (Table~B.1).

We propose TWINS (TWo-sample INference with Synthetic pretraining), which to our knowledge is the first foundation model for two-sample testing. A neural network reads the pooled sample without the labels and returns $V$ matrices of similarities between observations, which we call views. The labels enter only afterwards, through the sums of the similarities within the two samples, which are combined by a quadratic form as in \citet{chen2017new} and MATES. A difference confined to a few of many coordinates would be diluted in such sums, so TWINS also computes a rank statistic for each single coordinate, with weights returned by the network. The network is evaluated once per data set. The permutation test controls the type I error even when the data differ from those used to train the network. We train on tasks simulated from a distribution over pairs $(P,Q)$, the training prior, with fifteen types of change, which are ways of generating $Q$ from $P$.

TWINS also describes how $P$ and $Q$ differ. Existing tools show where two distributions differ, for example through the test locations of mean-embedding tests \citep{jitkrittum2016interpretable} or the predictions of a classifier \citep{lopez2016revisiting}, but they do not name the type of difference. This can be learned here, because the true difference is known in every simulated task. An explanation network reports the probabilities of seven types of difference between $P$ and $Q$, such as location, tails or dependence, and the coordinates that carry them. To our knowledge, no other multivariate two-sample test reports such probabilities. Another network estimates how far apart $P$ and $Q$ are, by the index of \citet{huang2024kernel}, which lies between zero for $P=Q$ and one for mutually singular $P$ and $Q$. The $p$-value does not measure this, because even a slight difference gives a small $p$-value in large samples. We calibrate the probabilities and an interval for the Monte Carlo estimate of the index on tasks drawn from the training prior. The tests and intervals for single coordinates do not depend on this prior.

Under the conditions of \cref{thm:marginal}, TWINS is consistent against a fixed marginal difference when $\log d=o(N)$. It also detects changes in dependence when the statistic of the learned views grows sufficiently fast. Ranking the labellings by their posterior probabilities gives the permutation test with the highest average power under the training prior among all tests whose level holds conditionally on the pooled sample, and a training loss close to its infimum means that little of this power is lost. For balanced samples in the symmetric local model of \cref{thm:local}, an MMD test with a kernel determined by the pooled sample maximises the second-order term in average power.

We also construct a benchmark for two-sample tests. A new test is usually evaluated in settings chosen by its authors, which makes it difficult to see which differences it fails to detect. For example, RISE \citep{zhou2023new}, a rank-based test on similarity graphs, and MATES are each the most powerful existing test in the settings of the paper that proposed it, but not in those of the other paper (\cref{sec:protocol-real}). Broader comparisons have at most $50$ variables \citep{kodalci2024neutralise,rolke2026power,stolte2026empirical}. Our benchmark has up to $1000$ variables and contains sixteen types of change in the marginals, the dependence or the composition of the population, three of which are not used in training, eight real tables with a natural division into two groups, and the settings in which RISE and MATES were proposed. We set the strengths of the changes by the power of eighteen existing tests, without TWINS, so that every comparison is made where at least one of them has power.

In each of the five examples of \cref{tab:intro}, TWINS is the most powerful of the six tests, with power at least $0.91$. In the benchmark, at strengths where the best of the eighteen tests has power $0.5$, TWINS has power at least $0.37$ for each of the sixteen types. Its average power is $0.65$ for the types used in training and $0.55$ for the other three. The highest values among the other tests that we compare are $0.36$ and $0.41$. Most of this gain comes from the learned views (\cref{sec:protocol-results}). In the settings in which RISE and MATES were proposed, TWINS has higher mean power than both. On the real tables, it keeps the level and has the best median rank of all tests. After a rejection on new simulated tasks, the type that TWINS considers most probable is present in $86\%$ of the data sets, against $77\%$ when the same explanation network is trained on classical summaries of the two samples only.
\Cref{sec:method} presents the method, \cref{sec:theory} the theory, \cref{sec:protocol} the experiments and \cref{sec:discussion} a discussion.

\section{Method}\label{sec:method}

\begin{figure}[!htb]
\centering
\includegraphics[width=\textwidth]{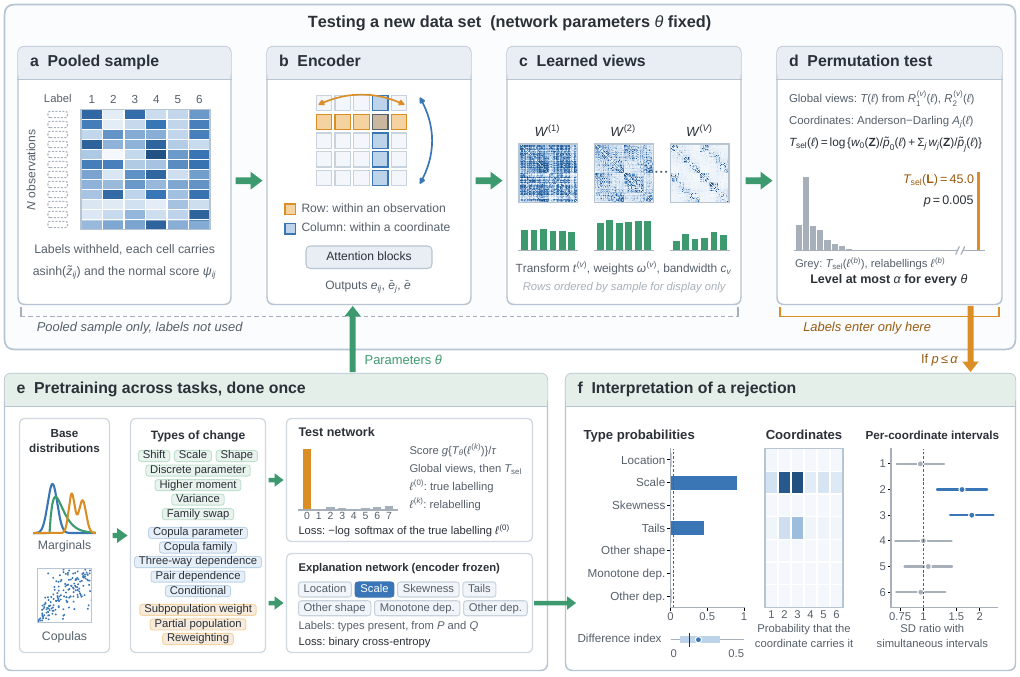}
\caption{Overview of TWINS. (a)--(d) Testing a new data set with the network parameters $\theta$ fixed. The labels enter only in (d). (e) Pretraining on simulated tasks. (f) Interpretation of a rejection (\cref{sec:explain}). The dark bars beyond the threshold form the type set, which can include absent types, here the tails. Below them are the estimate (dot), the interval (bar) and the true value (vertical line) of the difference index. The data set has $m=n=100$ and $d=6$, and coordinates 2 and 3 of $Q$ have standard deviation $1.5$.}
\label{fig:overview}
\end{figure}

We look for a test of $H_0:P=Q$ whose type I error is at most a given level $\alpha$ for every sample size, every $P$ and every trained network, and whose average power over the training prior is as high as possible (\cref{fig:overview}). Let $\bZ=(Z_1,\dots,Z_N)$, $N=m+n$, denote the pooled sample in a uniformly random order and $\bL=(L_1,\dots,L_N)$ its labels, where $L_i=1$ if $Z_i$ comes from the first sample. We also regard $\bZ$ as an $N\times d$ array with entries $z_{ij}$, whose column $j$ holds coordinate $j$ of all observations.

The labels take values in $\Lset=\{\ell\in\{0,1\}^N:\sum_i \ell_i=m\}$, where we assume $m,n\ge2$. Under $H_0$, the $Z_i$ are independent with distribution $P$, and $\bL$ given $\bZ$ is uniform on $\Lset$. We can therefore calibrate a statistic by its values at random labellings of the same pooled sample. Let $T_\theta(\bZ,\ell)$, or $T_\theta(\ell)$ where the pooled sample is clear, be a real-valued statistic whose parameters $\theta$ do not depend on the data being tested. With $B$ relabellings $\ell^{(1)},\dots,\ell^{(B)}$, uniform on $\Lset$, independent of each other and of the data, its permutation $p$-value is
\begin{equation}\label{eq:pvalue}
  p=\frac{1}{B+1}\Bigl[1+\sum_{b=1}^{B}\ind\{T_\theta(\bZ,\ell^{(b)})\ge T_\theta(\bZ,\bL)\}\Bigr],
\end{equation}
and $H_0$ is rejected when $p\le\alpha$. We require that $T_\theta(\bZ,\ell)$ be unchanged when the rows of $\bZ$ and the entries of $\ell$ are permuted together, so that the two samples can be stacked in any order. For fixed $\theta$, the type I error is then at most $\alpha$ for all $m$ and $n$ (\cref{prop:level}).

\subsection{Test Statistic}

Classical statistics are cheap to recompute at the $B+1$ labellings of \cref{eq:pvalue}, because they are computed in two steps. The MMD, the energy statistic and the edge-count statistics first turn the pooled sample into an $N\times N$ matrix of kernel values, distances or edges, and then sum its entries within and between groups. The first step determines which observations count as similar, and hence which differences can be detected, but only the second involves the labels. TWINS has the same two steps, but a neural network computes the matrices.

In general, let $G^{(1)},\dots,G^{(n_G)}$ be $N\times N$ matrices computed from $\bZ$, by the network $f_\theta$ or by a fixed rule. We consider statistics of the form
\begin{equation}\label{eq:form}
  T_\theta(\ell)=\mathcal H_\theta\Bigl[\frac{1}{\sqrt N}\sum_{i=1}^N\Bigl(\ell_i-\frac mN\Bigr)\,\mathcal F_\theta\bigl\{i,(G^{(1)}\ell)_i,\dots,(G^{(n_G)}\ell)_i\bigr\}\Bigr],
\end{equation}
where $\mathcal F_\theta$ combines the products at observation $i$, together with a representation of row $i$ computed from $\bZ$, into a vector, and $\mathcal H_\theta$ maps the sum to a number and may depend on $\bZ$. The labels enter only through $\ell_i-m/N$ and these products, so the network is evaluated once per data set, whatever the number of relabellings.

In TWINS, the network computes $V$ such matrices, and their sums within the two groups give a statistic $T(\ell)$. The ranks of each coordinate $j$ give a statistic $A_j(\ell)$ of this coordinate alone. The network also computes the weights that combine $T(\ell)$ with $A_1(\ell),\dots,A_d(\ell)$, and everything else is in closed form. The resulting statistic has the form \cref{eq:form} (Section~B.5). Within-group sums are a natural choice, because for small differences the test with the highest average power uses those of a single matrix (\cref{cor:local-mmd}).

Let $W^{(1)},\dots,W^{(V)}$ be the matrices returned by the network, which are symmetric with nonnegative entries and zero diagonals (\cref{sec:views}), each divided by the mean of its entries off the diagonal. Following \citet{cai2026mates}, we call $W^{(v)}$ the $v$th view. Its entry $W^{(v)}_{ik}$ is the similarity of observations $i$ and $k$. A labelling $\ell\in\Lset$ splits the observations into two groups, and the total similarities within them are
\begin{equation}\label{eq:R}
R^{(v)}_1(\ell)=\sum_{i<k}W^{(v)}_{ik}\,\ell_i\ell_k,\qquad
R^{(v)}_2(\ell)=\sum_{i<k}W^{(v)}_{ik}\,(1-\ell_i)(1-\ell_k).
\end{equation}
With $S_v=\sum_{i<k}W^{(v)}_{ik}$, the total similarity between the groups is $S_v-R^{(v)}_1(\ell)-R^{(v)}_2(\ell)$, so it adds no information. Write $\Epi$ and $\Covpi$ for the mean and covariance under relabelling, that is, over $\ell$ uniformly distributed on $\Lset$ with $\bZ$ held fixed. Every pair of observations has the same probability of falling into the first group, and likewise into the second, so that $\Epi R^{(v)}_1(\ell)=S_v\,m(m-1)/\{N(N-1)\}$ and $\Epi R^{(v)}_2(\ell)=S_v\,n(n-1)/\{N(N-1)\}$. A location shift can raise both sums above their means. If $Q$ is more spread out than $P$, the first sum may exceed its mean while the second falls below it.

The usual formula of the MMD U-statistic, applied to $W^{(v)}$, adds the average similarities within the two groups and subtracts twice the average similarity between them,
\begin{equation}\label{eq:mmd}
\begin{aligned}
\widehat{\mathrm{MMD}}{}^2_v(\ell)&=\frac{2R^{(v)}_1(\ell)}{m(m-1)}+\frac{2R^{(v)}_2(\ell)}{n(n-1)}-\frac{2\{S_v-R^{(v)}_1(\ell)-R^{(v)}_2(\ell)\}}{mn}\\
&=\frac{2(N-1)}{mn}\Bigl\{\frac{R^{(v)}_1(\ell)-\Epi R^{(v)}_1(\ell)}{m-1}+\frac{R^{(v)}_2(\ell)-\Epi R^{(v)}_2(\ell)}{n-1}\Bigr\}.
\end{aligned}
\end{equation}
Both coefficients are positive, so deviations of opposite signs, as under a difference in spread, cancel in part \citep{chen2017new}. We collect the sums of all views in $\bR(\ell)=\{R^{(1)}_1(\ell),\dots,R^{(V)}_1(\ell),R^{(1)}_2(\ell),\dots,R^{(V)}_2(\ell)\}^\top\in\RR^{2V}$, and let $\bmu=\Epi\bR(\ell)$ and $\bSigma=\Covpi\bR(\ell)$, also in closed form (Proposition~A.2). A combination $a^\top\bR(\ell)$ has variance $a^\top\bSigma a$ under relabelling, and we take the largest squared deviation in units of this variance as the statistic,
\begin{equation}\label{eq:T}
T(\ell)=\sup_{a\in\RR^{2V}\setminus\{0\}}\frac{[a^\top\{\bR(\ell)-\bmu\}]^2}{a^\top(\bSigma+\varepsilon I_{2V})a}=\{\bR(\ell)-\bmu\}^\top(\bSigma+\varepsilon I_{2V})^{-1}\{\bR(\ell)-\bmu\},
\end{equation}
where the small ridge $\varepsilon>0$ makes $\bSigma+\varepsilon I_{2V}$ invertible, and equality holds by Cauchy--Schwarz.

The covariance $\bSigma$ matters because the two sums of a view are usually negatively correlated under relabelling, so an increase of both, as under a shift, can be large in units of $\bSigma$ although it is small for either sum. For $\varepsilon=0$ and nonsingular $\bSigma$, $T(\ell)$ is the generalised edge-count statistic of \citet{chen2017new} when a nearest-neighbour graph is the only view, and the MATES statistic when the views compare powers of the coordinates, both with views that are fixed in advance (Section~B.4). For such $\varepsilon$ and $\bSigma$, it is also the sum of two such forms, one in the MMDs of the $V$ views and one in the $V$ differences $R^{(v)}_1(\ell)-R^{(v)}_2(\ell)$, because the two are uncorrelated under relabelling (Proposition~A.2(c)). The first is used by \citet{chatterjee2025boosting}, and the second responds to a difference in spread.

Each view compares two observations by a sum over all coordinates, so we call $W^{(1)},\dots,W^{(V)}$ the global views. The coordinate weights in this sum are computed without the labels and cannot in general single out the coordinates that differ. As a result, when only a few of many coordinates do, the others dilute their signal. Suppose, for example, that $d=1000$ independent normal statistics have variance one and mean zero, except for a single one with mean $4$. At $\alpha=0.05$, the test based on this statistic alone has power $0.98$, the test based on the largest absolute value has power $0.51$, and the test based on the sum of squares only $0.10$ \citep[cf.][]{cai2014two}. We therefore give every coordinate a statistic of its own and select among these statistics and $T(\ell)$ instead of adding them.

For coordinate $j$, let $A_j(\ell)$ be the two-sample Anderson--Darling statistic of column $j$ of $\bZ$ under the labelling $\ell$, in the midrank version of \citet{scholz1987k}, which allows ties,
\begin{equation}\label{eq:AD}
A_j(\ell)=\frac{mn(N-1)}{N^2}\sum_{x}\hat f_j(x)\,\frac{\{\hat F_{1j}(x;\ell)-\hat F_{2j}(x;\ell)\}^2}{\hat F_j(x)\{1-\hat F_j(x)\}-\hat f_j(x)/4}.
\end{equation}
The sum is over the distinct values $x$ of the column, $\hat f_j(x)$ is the proportion of entries equal to $x$, and $\hat F_{1j}$, $\hat F_{2j}$ and $\hat F_j$ are the empirical distribution functions of the two groups and of the pooled sample, with entries equal to $x$ counted by one half. Under relabelling, the term of each $x$ has mean $\hat f_j(x)$, so that $\Epi A_j(\ell)=1$. $A_j(\ell)$ depends only on the ranks of the column and in large samples detects every difference between the marginals (\cref{thm:marginal}).

It remains to combine $T(\ell)$ with these statistics. Under relabelling, $T(\ell)$ has mean $\operatorname{tr}\{\bSigma(\bSigma+\varepsilon I_{2V})^{-1}\}\le2V$ and $A_j(\ell)$ has mean one, so they cannot be compared directly. We replace them by the approximate tail probabilities
\begin{equation}\label{eq:tail}
\tilde p_0(\ell)=\PP\{\chi^2_{2V}\ge T(\ell)\},\qquad
\tilde p_j(\ell)=\PP\Bigl\{\sum_{k=1}^\infty\frac{U_k^2}{k(k+1)}\ge A_j(\ell)\Bigr\}\quad(j=1,\dots,d),
\end{equation}
where $T(\ell)$ and $A_j(\ell)$ are held fixed and $U_1,U_2,\dots$ are independent standard normal variables. The $\chi^2_{2V}$ distribution is that of $T(\ell)$ for Gaussian $\bR(\ell)$, nonsingular $\bSigma$ and $\varepsilon=0$ (Remark~A.2), and the series is the limit of $A_j(\ell)$ for continuous data. The accuracy of these probabilities, which is lower for a column with many ties, affects the power but not the level, because the final statistic is calibrated by relabelling. With weights $w_0(\bZ),\dots,w_d(\bZ)\ge0$ that sum to one, computed by the network from the pooled sample, the selection statistic is
\begin{equation}\label{eq:Tsel}
T_{\mathrm{sel}}(\ell)=\log\Bigl\{\frac{w_0(\bZ)}{\tilde p_0(\ell)}+\sum_{j=1}^{d}\frac{w_j(\bZ)}{\tilde p_j(\ell)}\Bigr\},
\end{equation}
and TWINS is the test \cref{eq:pvalue} with $T_\theta(\ell)=T_{\mathrm{sel}}(\ell)$ (\cref{alg:test}). The logarithm does not change the $p$-value. It puts the statistic on the scale of a log probability, on which the training loss of \cref{sec:training} compares labellings (\cref{thm:np}(b)).

The sum in \cref{eq:Tsel} lies between its largest term and $d+1$ times this term, so one small tail probability suffices to make it large, while several moderate ones add up. With exact tail probabilities, the largest term alone gives a test that rejects under full enumeration whenever one of the statistics has a permutation $p$-value of at most $\alpha w_j(\bZ)$ (Proposition~A.4). For the sum in \cref{eq:Tsel}, the sufficient threshold in \cref{prop:selection} also depends on $\log(d+2)$ and on the discrepancy between the approximate and the exact tails. In the example above, combining the $1000$ statistics with equal weights gives power $0.51$. A weight of $0.1$ on the one that differs, if it stands out in the pooled sample, raises the power to $0.89$.

\subsection{Network Architecture}\label{sec:views}

To compare two observations, a classical test fixes in advance the scale of each coordinate, the weight of each coordinate and how fast the similarity falls with the distance. Instead, the network of TWINS computes these three quantities from the pooled sample.

The network reads two values for every entry, or cell, of $\bZ$. The first is $\asinh(\tilde z_{ij})$, where $\tilde z_{ij}$ is $z_{ij}$ standardised by the median and the interquartile range of its column, or by the standard deviation if this range is zero. The second is the normal score $\psi_{ij}=\Phi^{-1}\{(r_{ij}-0.5)/N\}$, where $\Phi$ is the standard normal distribution function and $r_{ij}$ is the rank of $z_{ij}$ in column $j$, with average ranks for ties. The first value keeps the shape of the marginal and the second removes it. The transformer layers of the network, its encoder, turn the two values into a representation of the cell and update it by weighted averages over the cells of its row and of its column, as in TabPFN v2 but without any labels. They return a vector $e_{ij}\in\RR^{d_{\mathrm{model}}}$ for every cell, with means $\bar e_j=N^{-1}\sum_ie_{ij}$ over column $j$ and $\bar e=(Nd)^{-1}\sum_{i,j}e_{ij}$ over all cells. All rows and all columns share the same parameters, so one network $f_\theta$ applies to any $N$ and $d$ and is equivariant in the rows, that is, permuting the rows of $\bZ$ permutes the views in the same way (Section~B.4).

For $v=1,\dots,V$, the three quantities are then computed as
\begin{equation}\label{eq:views}
\begin{gathered}
t^{(v)}_{ij}=a_v^\top e_{ij},\qquad
\omega^{(v)}_j=\sigmoid(b_v^\top\bar e_j+\beta_v),\qquad
c_v=\exp(\gamma_v^\top\bar e+\gamma_{v0}),\\
D^{(v)}_{ik}=\sum_{j=1}^d\omega^{(v)}_j\,\bigl|t^{(v)}_{ij}-t^{(v)}_{kj}\bigr|,\qquad
W^{(v)}_{ik}=\exp\bigl\{-D^{(v)}_{ik}/(c_v\,\bar D^{(v)})\bigr\}\ (i\neq k),\qquad W^{(v)}_{ii}=0.
\end{gathered}
\end{equation}
Here $t^{(v)}_{ij}$ is the value of coordinate $j$ on the learned scale. Because $e_{ij}$ also depends on the other cells of row $i$, it can reflect how coordinate $j$ varies with the others, and a view can respond to a change of dependence that keeps every marginal. Next, $\omega^{(v)}_j$ is the weight of coordinate $j$ and $c_v$, clipped to a fixed interval, is the bandwidth relative to $\bar D^{(v)}$, the lower median of $D^{(v)}_{ik}$ over pairs $i<k$ with different inputs to the network. The parameters $a_v,b_v,\gamma_v\in\RR^{d_{\mathrm{model}}}$ and $\beta_v,\gamma_{v0}\in\RR$ are part of $\theta$. With $t^{(v)}_{ij}=z_{ij}$, $\omega^{(v)}_j=1$ and $c_v=1$, the view is the Laplace kernel with the median heuristic. A small $c_v$ gives a view like a nearest-neighbour graph and a large one an MMD near an energy statistic (Section~B.4).

\begin{figure}[!htb]
\centering
\includegraphics[width=\textwidth]{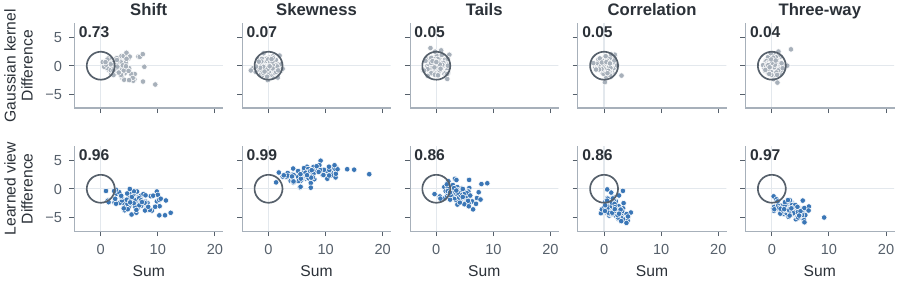}
\caption{The five changes of \cref{tab:intro}: standardised sum $R_1(\bL)+R_2(\bL)$ and difference $R_1(\bL)-R_2(\bL)$ of the within-group sums on $100$ data sets each, for the Gaussian kernel of the MMD test and for the learned view with points farthest from the origin on average. The circle contains about $95\%$ of the points under $H_0$, and the numbers are the shares outside it.}\label{fig:views}
\end{figure}

We compare the learned views with a Gaussian kernel on the five examples of \cref{tab:intro} (\cref{fig:views}). Since $m=n$ there, a view enters $T(\ell)$ through the sum of its two within-group sums, on which its MMD is based, and through their difference, and the two are uncorrelated under relabelling (Proposition~A.2(c)). With the Gaussian kernel, only the shift moves the points away from the origin, so in the other four examples no combination of the two sums has power. In contrast, for each of the five changes there is a learned view that moves $86\%$ to $99\%$ of the points out of the circle, and different changes are found by different views. Under the two changes of dependence, the difference is negative, because in the view shown the observations from $Q$ are the more similar ones.

The pooled sample can indicate even without its labels in which coordinates $P$ and $Q$ differ, for example when only a few of them are bimodal. The selection weights of \cref{eq:Tsel} are therefore computed from the same representation,
\begin{equation}\label{eq:weights}
  w_0(\bZ)=\sigmoid(s_0+s_{\mathrm G}^\top\bar e),\qquad w_j(\bZ)=\{1-w_0(\bZ)\}\,\frac{\exp(s_{\mathrm C}^\top\bar e_j)}{\sum_{k=1}^{d}\exp(s_{\mathrm C}^\top\bar e_k)}\quad(j\ge1),
\end{equation}
where $s_0\in\RR$ and $s_{\mathrm G},s_{\mathrm C}\in\RR^{d_{\mathrm{model}}}$ are also part of $\theta$.

\begin{algorithm}[!htb]
\spacingset{1.1}
\DontPrintSemicolon
\caption{The test of TWINS}\label{alg:test}
\KwIn{samples $\bm X\in\RR^{m\times d}$ and $\bm Y\in\RR^{n\times d}$, a trained network $f_\theta$, the number of relabellings $B$ and the level $\alpha$.}
Form $\bZ$ by stacking $\bm X$ and $\bm Y$, remove constant columns, and let $\ell^{(0)}=\bL=(1,\dots,1,0,\dots,0)$\;
Without the labels, compute $e_{ij}$ by the network, the views by \cref{eq:views}, each divided by its mean off the diagonal, and the weights by \cref{eq:weights}\;
Compute $\bmu$ and $\bSigma$ by Proposition~A.2, and sort each column of $\bZ$\;
Draw $\ell^{(1)},\dots,\ell^{(B)}$ independently and uniformly from $\Lset$\;
\For{$b=0,\dots,B$}{
Compute $\bR(\ell^{(b)})$ by \cref{eq:R}, $T(\ell^{(b)})$ by \cref{eq:T} and $A_1(\ell^{(b)}),\dots,A_d(\ell^{(b)})$ by \cref{eq:AD}\;
Compute the tail probabilities by \cref{eq:tail} and $T_{\mathrm{sel}}(\ell^{(b)})$ by \cref{eq:Tsel}\;
}
\KwOut{$p=|\{b\in\{0,\dots,B\}:T_{\mathrm{sel}}(\ell^{(b)})\ge T_{\mathrm{sel}}(\ell^{(0)})\}|/(B+1)$. Reject $H_0$ if $p\le\alpha$.}
\end{algorithm}

\subsection{Training}\label{sec:training}

We train the network to distinguish the observed labelling from random relabellings across a wide range of alternatives, which are drawn from the training prior. In each simulated task, $P$ has continuous, discrete or zero-inflated marginals with a random dependence structure, $Q$ is obtained from $P$ by one of fifteen types of change, and the sizes are drawn from $50\le N\le500$ and $1\le d\le1000$. Seven types change marginals, for example by a shift, by a change of scale, or by the higher-moment change and the family swap, which keep the mean and the variance. Five change the dependence between coordinates. Three change the composition of the population, through its subpopulation weights, the distribution of a part of the observations or a reweighting (Section~C).

We draw the strength of the change on the scale of the power of the permutation oracle, the level-$\alpha$ permutation test that uses the true $P$ and $Q$ and ranks labellings by their joint likelihood. With all labellings enumerated and randomisation at the cutoff, its power bounds that of every test whose level, conditionally on the pooled sample, is at most $\alpha$ (Proposition~B.1), so it measures the difficulty of a task (Section~B.1).

In the loss, we compare the observed labelling $\ell^{(0)}=\bL$ of a task with $K-1$ labellings $\ell^{(1)},\dots,\ell^{(K-1)}$ drawn independently and uniformly from $\Lset$, where $K\ge2$. The test \cref{eq:pvalue} with $B=K-1$ rejects at level $1/K$ if and only if $T_\theta(\ell^{(0)})>\max_{1\le k<K}T_\theta(\ell^{(k)})$. The loss of noise-contrastive estimation \citep{gutmann2010noise,oord2018representation} is minus the logarithm of a smoothed indicator of this event,
\begin{equation}\label{eq:nce}
  -\frac{g\{T_\theta(\ell^{(0)})\}}{\tau}+\log\sum_{k=0}^{K-1}\exp\Bigl[\frac{g\{T_\theta(\ell^{(k)})\}}{\tau}\Bigr],
\end{equation}
averaged over tasks, where $\tau>0$ is a temperature and $g$ is increasing. We first train the global views alone and then include the statistics of the coordinates, with $T_\theta(\ell)=T_{\mathrm{sel}}(\ell)$ and $g$ the identity (Section~B.4). By \cref{thm:np}, the average power under the training prior approaches the highest possible as the population loss approaches its infimum.

After training, the network is applied to new data without further fitting, and only the level $\alpha$ and the number $B$ of relabellings have to be chosen. The $p$-value cannot be smaller than $1/(B+1)$. We use $B=199$ in the benchmark, where many data sets are tested at level $0.05$, and recommend a larger number, such as $B=9{,}999$, for a single data set. A large $B$ is affordable because the network is evaluated only once, at a cost of order $Nd(N+d)$, whereas a relabelling adds only order $N(N+d)$. The power is maximised on average over the training prior, so TWINS is intended for sample sizes and dimensions as in training.

\subsection{Interpretation of a Rejection}\label{sec:explain}

After a rejection, TWINS estimates which types of difference are present, in which coordinates, and how large the difference is. These estimates are learned from simulated tasks by two further networks, which read the representation $e_{ij}$ of the fixed test network $f_\theta$.

The types of change of \cref{sec:training} say how $Q$ was generated from $P$. However, such a mechanism is not known for real data, so an explanation should describe the difference itself. Since a distribution is determined by its marginals and its copula, we distinguish five types of difference in the marginals, namely location, scale, skewness, tails and other shape, and two in the copula, monotone dependence and other dependence, where the two types called other cover the differences that the rest do not. The first five are measured by differences in the $L$-moments of a coordinate and monotone dependence by the difference of the Spearman correlation matrices. We call a type present, and say that a coordinate carries it, when its measure is large relative to its sampling variation at the given $m$ and $n$. Section~B.3 gives the seven measures and the exact rule.

The first of the two networks, the explanation network, reads the representation of the test network and classical summaries of the two samples, such as differences of $L$-moments. With $u$ denoting all its inputs, it returns the probabilities $\pi_k(u)$ that type $k$ is present and $\rho_{jk}(u)$ that coordinate $j$ carries type $k$, which are calibrated on further tasks from the training prior. Since several types can be present, TWINS reports the type set $C(u)=\{k:\pi_k(u)\ge\hat s\}$. For a given $\alpha_C\in(0,1)$, the threshold $\hat s$ is set on the calibration tasks so that, with probability at least $1-\alpha_C$, $C(u)$ contains all types present in a new task from the prior that has at least one (Proposition~A.6(b)). For each $k$ in $C(u)$, TWINS also reports the coordinates $j$ with $\rho_{jk}(u)$ above a threshold set in the same way (Section~B.3).

The measures of the seven types have different units. For the size of the overall difference, we use the kernel measure of multi-sample dissimilarity of \citet{huang2024kernel} with the discrete kernel on the labels, which we call the difference index. Draw $Z$ from the mixture $(m/N)P+(n/N)Q$, and let $\varphi(z)$ be the probability that $Z=z$ comes from $P$. The index
\begin{equation}
\Delta=1-\frac{\EE[\varphi(Z)\{1-\varphi(Z)\}]}{mn/N^2}
\end{equation}
is the proportion of the variance of the label explained by the observation. It lies in $[0,1]$, equals $0$ if and only if $P=Q$, and equals $1$ if and only if $P$ and $Q$ are mutually singular. For $m=n$ and two normal distributions with variance one, $\Delta$ is $0.06$, $0.20$ and $0.55$ when the means differ by $0.5$, $1$ and $2$. Unlike the $p$-value, $\Delta$ depends on the sample sizes only through $m/n$. In the training tasks, the known densities give a Monte Carlo estimate $\widehat\Delta$, from which the second network, the index head, learns. By conformalised quantile regression \citep{romano2019conformalized}, it also returns an interval that contains $\widehat\Delta$, projected onto $[0,1]$, for a new task from the prior with a chosen probability of at least $1-\alpha_\Delta$ (Proposition~A.6(c)).

The probabilities above are over tasks from the training prior before selection by the main test, and real data need not resemble them. We therefore also apply the test to each coordinate. This gives $p$-values $p_1,\dots,p_d$ for the hypotheses $H_{0j}$ that the $j$th marginals of $P$ and $Q$ are equal (Section~D.2). Holm's procedure at a chosen level $\alpha'$ then controls the familywise error rate for every pair $(P,Q)$, also when its rejections are reported only after the main test rejects (Proposition~A.6(d)). Bootstrap intervals for the mean difference, the log ratio of the standard deviations and the differences in skewness and kurtosis of every coordinate are asymptotically simultaneous under the conditions of Section~B.3.

\section{Theory}\label{sec:theory}

\subsection{Validity, Consistency and Optimality}

Proofs and further results are in Section~A. For a permutation $\sigma$ of $\{1,\dots,N\}$, let $\bZ_\sigma$ and $\ell_\sigma$ be the sample and the labels after row $i$ and its label are moved to position $\sigma(i)$. Consider statistics with
\begin{equation}\label{eq:invariance}
  T_\theta(\bZ_\sigma,\ell_\sigma)=T_\theta(\bZ,\ell)\qquad\text{for all }\sigma,\ \bZ\text{ and }\ell.
\end{equation}

\begin{proposition}\label{prop:level}
Suppose that $\theta$ does not depend on the data being tested and that \cref{eq:invariance} holds. Under $H_0$, the $p$-value \cref{eq:pvalue} satisfies $\PP(p\le\alpha)\le\alpha$ for all $\alpha\in(0,1)$, $m$, $n$, $d$, $B$ and $P$. For $f_\theta$ equivariant in the rows, $T(\ell)$ and $T_{\mathrm{sel}}(\ell)$ satisfy \cref{eq:invariance}.
\end{proposition}

\Cref{prop:level} makes no assumption on $P$ and covers heavy tails, ties and $d>N$. For consistency, let $F_j$ and $G_j$ be the distribution functions of coordinate $j$ under $P$ and $Q$, with a jump counted by one half as in \cref{eq:AD}, and let $H_j$ be its marginal under $(mP+nQ)/N$. The distance $\delta_j=\int(F_j-G_j)^2\,dH_j$ is zero if and only if the two marginals agree.

\begin{theorem}\label{thm:marginal}
Let $\theta$ and $B$ be fixed with $1/(B+1)\le\alpha$. As $N\to\infty$, let $m/N$ stay in a closed subinterval of $(0,1)$, while $d$, $P$ and $Q$ may change with $N$, and let every $\bar D^{(v)}$ in \cref{eq:views} be positive with probability tending to one. Then $\PP(p\le\alpha)\to1$ if (a) $N\max_j\delta_j/\log(d+1)\to\infty$ or (b) $T(\bL)/\log(d+1)\to\infty$ in probability.
\end{theorem}

By part (a), a fixed marginal difference suffices for consistency when $\log d=o(N)$ \citep[cf.][]{cai2014two}. Part (b) also covers differences that keep every marginal, such as changes of dependence, if the learned views respond to them. For fixed $d$, it suffices by \cref{eq:T} that the MMD of one view diverges in units of its standard deviation under relabelling, up to the ridge. In the last two columns of \cref{tab:intro}, for example, all marginals of $P$ and $Q$ agree, so part (a) does not apply, and the power of TWINS comes from the learned views (\cref{fig:views}).

To study the average power, fix $m$, $n$ and $d$, let $\Pi$ be a distribution over pairs $(P,Q)$ of distributions on $\RR^d$, and generate a task by
\[
  (P,Q)\sim\Pi,\qquad \bL\sim\mathrm{Unif}(\Lset),\qquad Z_i\mid(P,Q,\bL)\stackrel{\mathrm{ind}}{\sim}L_iP+(1-L_i)Q,\quad i=1,\dots,N.
\]
The training tasks of \cref{sec:training} are of this kind, with $\Pi$ the training prior. We write $\EE_\Pi$ and $\PP_\Pi$ for expectations and probabilities under this scheme. Given the pooled sample, the labelling $\ell$ has posterior probability $\pi_\Pi(\ell\mid\bZ)=\PP_\Pi(\bL=\ell\mid\bZ)$. When all $P$ and $Q$ have densities $p$ and $q$ with respect to a common $\sigma$-finite measure, $\pi_\Pi(\ell\mid\bZ)$ is proportional to $\int\prod_ip(Z_i)^{\ell_i}q(Z_i)^{1-\ell_i}\,\Pi(dP,dQ)$.

A test that rejects $H_0$ with probability $\phi(\bZ,\ell)$ has conditional level $\alpha$ if $\sum_{\ell\in\Lset}\phi(\bZ,\ell)\le\alpha|\Lset|$ for every $\bZ$. It then has level $\alpha$ under every distribution in $H_0$, and TWINS, averaged over its random relabellings, is such a test. Let $\phi^*$ be the permutation test that rejects for large $\pi_\Pi(\ell\mid\bZ)$, randomised at the cutoff so that $\sum_{\ell\in\Lset}\phi^*(\bZ,\ell)=\alpha|\Lset|$. To connect $\phi^*$ with the training loss, let, for a real-valued score $h(\bZ,\ell)$,
\[
  \mathcal R_K(h)=\EE_\Pi\Bigl[-\log\frac{\exp\{h(\bZ,\ell^{(0)})\}}{\sum_{k=0}^{K-1}\exp\{h(\bZ,\ell^{(k)})\}}\Bigr],\qquad\ell^{(0)}=\bL,\quad\ell^{(1)},\dots,\ell^{(K-1)}\iid\mathrm{Unif}(\Lset).
\]
The training loss \cref{eq:nce} is the empirical version of $\mathcal R_K(h)$ with $h(\bZ,\ell)=g\{T_\theta(\ell)\}/\tau$. Let $\mathcal R_K^*=\inf_h\mathcal R_K(h)$ over all real-valued measurable scores $h$. Put the $K$ candidates in uniformly random order $a_0,\dots,a_{K-1}$, and let $\bm q$ and $\bm v$ be the probability vectors with $q_j\propto\pi_\Pi(a_j\mid\bZ)$ and $v_j\propto\exp\{h(\bZ,a_j)\}$. Let $\mathcal P_{B,\alpha}(h)$ be the average power of the test \cref{eq:pvalue} with statistic $h(\bZ,\ell)$ and ties broken at random, that is, the probability under $\Pi$ that $\bL$ has one of the $\lfloor\alpha(B+1)\rfloor\ge1$ largest scores among the $B+1$ labellings.

\begin{theorem}\label{thm:np}
\begin{enumerate}[label=(\alph*)]
\item $\EE_\Pi\phi^*(\bZ,\bL)\ge\EE_\Pi\phi(\bZ,\bL)$ for every test $\phi$ of conditional level $\alpha$.
\item For $K\ge2$ and every $h$ with $\mathcal R_K(h)<\infty$,
\[
  \mathcal R_K(h)-\mathcal R_K^*=\EE_\Pi\,\mathrm{KL}(\bm q\,\|\,\bm v)\ge0,
\]
where $\mathrm{KL}$ is the Kullback--Leibler divergence. The infimum is attained if and only if $\pi_\Pi(\ell\mid\bZ)>0$ for all $\ell\in\Lset$ almost surely. The minimisers are then $h(\bZ,\ell)=\log\pi_\Pi(\ell\mid\bZ)+c(\bZ)$, up to null sets, and their permutation test, randomised at the cutoff, is $\phi^*$. Otherwise, $\mathcal R_K^*$ is approached by scores with the order and ties of $\pi_\Pi$.
\item For $2\le K\le B+1$ and every $h$ with $\mathcal R_K(h)<\infty$,
\[
  0\le\mathcal P_{B,\alpha}(\pi_\Pi)-\mathcal P_{B,\alpha}(h)\le c_{K,B,\alpha}\bigl[2\{\mathcal R_K(h)-\mathcal R_K^*\}\bigr]^{1/2},
\]
where the constant $c_{K,B,\alpha}$ in Eq.~\textup{(A.4)} depends only on $K$, $B$ and $\alpha$ (Remark~A.1). It is $1$ for $B=K-1$ and $\alpha=1/K$, and $2.47$ for $K=32$, $B=199$ and $\alpha=0.05$.
\end{enumerate}
\end{theorem}

Part (a) is the Neyman--Pearson lemma given the pooled sample, with the power averaged over $\Pi$ as in \citet{andrews1994optimal}. Since the density of the pooled sample under $H_0$ does not depend on the labelling, $\pi_\Pi(\ell\mid\bZ)$ is, up to a factor that depends on $\bZ$ only, a Bayes factor, which $\phi^*$ uses as a test statistic \citep{good1992bayes}. The $p$-value \cref{eq:pvalue} counts ties against rejection, which differs from random tie breaking only when the observed score is tied across the cutoff (Remark~A.1). The minimiser in (b) is known from noise-contrastive estimation \citep{oord2018representation}. Part (c) is new and covers networks that do not reach the minimum. As the loss of a network approaches $\mathcal R_K^*$, the average power of its test approaches that of the test that orders the labellings by $\pi_\Pi$, at every level $\alpha$ and for every $B\ge K-1$. If $\Pi$ mixes several types of change, the same holds for each type, up to a condition on ties (Proposition~A.1).

\subsection{Local Optimality and Selection}

\Cref{thm:np} does not give the form of the optimal statistic. However, we can derive this form when $P$ and $Q$ are close. For a base density $f_0$ with respect to a fixed $\sigma$-finite measure, a function $\xi$ with $\EE_{f_0}\xi(Z)=0$ and $t\ge0$ such that both normalising constants are finite, let
\[
  p(z)\propto f_0(z)e^{t\xi(z)/2},\qquad q(z)\propto f_0(z)e^{-t\xi(z)/2},\qquad\text{so that}\quad\log\frac{p(z)}{q(z)}=t\xi(z)+\text{constant}.
\]
For a normal $f_0$, $\xi$ is linear for a shift and quadratic for a change of scale. Let $\Gamma$ be a distribution of $(f_0,\xi)$ and $\Pi_t$ the induced prior, which is symmetric in $P$ and $Q$ if, under $\Gamma$,
\begin{equation}\label{eq:symmetry}
  (f_0,-\xi)\overset{d}{=}(f_0,\xi).
\end{equation}
For $m=n$ this is no restriction for TWINS, because $T_{\mathrm{sel}}(\ell)=T_{\mathrm{sel}}(\mathbf 1-\ell)$, so its loss is the same under the symmetrised prior. Remark~A.5 treats priors that are not symmetric. For small $t$, the best statistic depends on the prior only through the second moments of $\xi$ at the observations, given the pooled sample. With $\xi_{\bZ}=\{\xi(Z_1),\dots,\xi(Z_N)\}^\top$ and $\tilde\ell=\ell-\tfrac12\mathbf 1$, let
\[
  \Gamma_{\bZ}(df_0,d\xi)\propto\prod_{i=1}^Nf_0(Z_i)\,\Gamma(df_0,d\xi),\qquad\Omega_{\bZ}=\EE_{\Gamma_{\bZ}}(\xi_{\bZ}\xi_{\bZ}^\top),\qquad T_\Omega(\ell)=\tilde\ell^\top\Omega_{\bZ}\tilde\ell,
\]
where $\Gamma_{\bZ}$ is the posterior of $(f_0,\xi)$ given the pooled sample at $t=0$. Under \cref{eq:symmetry}, $\EE_{\Gamma_{\bZ}}\xi_{\bZ}=0$, so $t^2\Omega_{\bZ}$ is the posterior covariance matrix of $t\xi(Z_1),\dots,t\xi(Z_N)$, the centred log density ratio at the observations. Let $\phi_\Omega$ be the permutation test that rejects for large $T_\Omega(\ell)$, randomised at the cutoff so that $\sum_{\ell\in\Lset}\phi_\Omega(\bZ,\ell)=\alpha|\Lset|$, and let $\EE_0$ be $\EE_\Pi$ at $t=0$.

\begin{theorem}\label{thm:local}
Suppose that \cref{eq:symmetry} holds and that $\EE_{f_0}\exp\{|\xi(Z)|\}\le M$ almost surely under $\Gamma$ for a constant $M$. For every test $\phi$ with $\sum_{\ell\in\Lset}\phi(\bZ,\ell)=\alpha|\Lset|$ and every $t\in[0,N^{-1/2}]$,
\[
  \EE_{\Pi_t}\phi(\bZ,\bL)=\alpha+\frac{t^2}{2}\,\EE_0\bigl[\Covpi\{\phi(\bZ,\ell),T_\Omega(\ell)\}\bigr]+O(N^2t^4),
\]
where the $O(N^2t^4)$ term is at most $cN^2t^4$ in absolute value and $c$ depends only on $M$. The coefficient of $t^2$ is largest for $\phi=\phi_\Omega$, so $\EE_{\Pi_t}\phi_\Omega(\bZ,\bL)\ge\EE_{\Pi_t}\phi(\bZ,\bL)-2cN^2t^4$.
\end{theorem}

The moment condition holds, for example, for bounded shifts of a standard normal distribution. The second term is at most of order $Nt^2$ and the remainder of order $(Nt^2)^2$. The theorem therefore shows how to compare observations when $t$ is a small multiple of $N^{-1/2}$, the order at which $N$ observations begin to detect a difference. The statistic $T_\Omega(\ell)$ is a quadratic form in the labels whose matrix, like a view, depends on $\bZ$ only. In the score test for random effects in regression, this matrix is fixed \citep{goeman2006testing}, but here it is the posterior covariance given $\bZ$. For $m=n$, $\phi_\Omega$ is an MMD test with this kernel matrix.

\begin{corollary}\label{cor:local-mmd}
Under the conditions of \cref{thm:local}, let $R_1(\ell)$ and $R_2(\ell)$ be the within-group sums \cref{eq:R} computed with the unnormalised weights $(\Omega_{\bZ})_{ii'}+\kappa$, $i\neq i'$, where $\kappa=\kappa(\bZ)$ makes them nonnegative. Then $T_\Omega(\ell)=R_1(\ell)+R_2(\ell)+c(\bZ)$, where $c(\bZ)$ does not depend on $\ell$. If $m=n$, $\phi_\Omega$ is the permutation test based on the MMD statistic \cref{eq:mmd} with $\Omega_{\bZ}$ as the kernel matrix. If, moreover, $\xi(z)=\zeta(z)-\EE_{f_0}\zeta(Z)$ for a random function $\zeta$ that is independent of $f_0$ and has finite second moments $\EE_\Gamma\zeta(x)^2$, then $\phi_\Omega$ is the permutation MMD test with kernel $k(x,y)=\EE_\Gamma\{\zeta(x)\zeta(y)\}$.
\end{corollary}

The two sums have equal weights here because the matrix $\Omega_{\bZ}$ fits the difference, so that both sums tend to exceed their means even for a change of scale. A learned view only approximates this matrix, and $T(\ell)$ therefore keeps the two sums apart.

By \cref{cor:local-mmd}, a fixed kernel is locally optimal for $m=n$ when $\zeta$ does not depend on the base distribution. Otherwise, the optimal entry for two observations in general depends on the whole pooled sample. For example, if $\xi$ varies on the scale of $f_0$, $\Omega_{\bZ}$ is, up to centring, the average of a kernel over the posterior of its bandwidth, and the median heuristic is a plug-in approximation to this average (Remark~A.4). The posterior covariance cannot be computed in general, but like the views, it depends on the pooled sample alone.

For larger multiples $t$ of $N^{-1/2}$, with power well above $\alpha$, it also matters how the evidence is combined. Under a normal approximation, the posterior probability of a labelling is a weighted sum of exponentials with one term for each type of change in the prior, whose exponent is, up to a constant, the sum $R_1(\ell)+R_2(\ell)$ of a view that belongs to this type (Proposition~A.5). This is a reason to use several views. It is also the pattern of \cref{eq:Tsel}, where a change confined to coordinate $j$ plays the role of a type and $1/\tilde p_j(\ell)$ grows exponentially in $A_j(\ell)$. The largest exponents dominate, so the best test selects among types.

Each view costs two degrees of freedom in \cref{eq:T}, so under a Gaussian approximation a further view raises the power only if it adds enough noncentrality (Proposition~A.3). This cost is small for a few views but prohibitive for hundreds of single coordinates, so $T_{\mathrm{sel}}(\ell)$ selects among them. The cost of this selection can be bounded without asymptotics. Let $p_{\mathrm{sel}}=|\{\ell\in\Lset:T_{\mathrm{sel}}(\ell)\ge T_{\mathrm{sel}}(\bL)\}|/|\Lset|$ be the $p$-value of $T_{\mathrm{sel}}(\ell)$ over all relabellings.

\begin{proposition}\label{prop:selection}
For every $\bZ$ and $\bL$, let $C\ge1$ satisfy $|\{\ell\in\Lset:\tilde p_j(\ell)\le u\}|\le Cu|\Lset|$ for every $j$ with $w_j(\bZ)>0$ and every $u\in[w_j(\bZ)e^{-T_{\mathrm{sel}}(\bL)},1]$. Then
\[
  p_{\mathrm{sel}}\le2Ce^{-T_{\mathrm{sel}}(\bL)}\sum_{j:\,w_j(\bZ)>0}w_j(\bZ)\log\Bigl\{1+\frac{1}{w_j(\bZ)}\Bigr\}\le2C\log(d+2)\,e^{-T_{\mathrm{sel}}(\bL)}.
\]
In particular, $p_{\mathrm{sel}}\le\alpha$ if $\tilde p_j(\bL)\le\alpha w_j(\bZ)/\{2C\log(d+2)\}$ for some $j$ with $w_j(\bZ)>0$.
\end{proposition}

The test thus rejects when one of its $d+1$ statistics is significant at a level reduced by its weight, a logarithmic factor and the error $C$ of the approximate tail probabilities. It is one if they are exact but can grow with $N$ even for a single binary coordinate (Section~A.1). For $w_j(\bZ)=1/(2d)$ and bounded $C$, this raises the critical value of a $\chi^2_1$ statistic by order $\log d$, while the sum of $d$ of them needs noncentrality of order $d^{1/2}$ for fixed power.

\section{Experiments}\label{sec:protocol}

\subsection{Settings and Competing Methods}

Our benchmark has three parts, a simulation study, real tables and settings from the literature. All data sets are fixed, so any test can be run on them. Each instance of the simulation study fixes a base distribution $P$, drawn from the families used in training, a type of change and the coordinates on which it acts. Then $Q(\eta)$ is $P$ changed with strength $\eta\in(0,\eta_{\max}]$, where the largest strength $\eta_{\max}$ depends on the type (Section~C). Because $P$ and $Q(\eta)$ have explicit densities, the permutation oracle of \cref{sec:training} gives an upper bound for the power. The sizes are $N\in\{50,200,500\}$ and $d\in\{1,5,50,200,1000\}$, with a share of the smaller group of $0.5$ or $0.2$. Besides the types of the training prior, there are three held-out types, which are not used in training. These are recording errors, such as added noise or a wrong unit, a shift of coordinates with a finite endpoint (support shift) and contamination by observations from another family or subpopulation.

We set the strength of each change by eighteen existing tests, called the reference tests, and do not use TWINS in this choice. For each instance, we fit a nondecreasing curve in $\eta$ to the largest of their rejection rates (Section~D.2) and test at two strengths, $\eta_{50}$ and $\eta_{80}$, at which this curve equals $0.5$ and $0.8$. The benchmark contains the instances whose curve reaches $0.5$, $869$ with thirteen of the fifteen types of change of the training prior and $177$ with the held-out types. The changes of the copula family and of pair dependence, and a held-out change of tail dependence, are left out because their signal is too weak for all tests that we compare (Section~D.2). We call an instance at one strength, with $100$ new data sets, an alternative. Null data sets with $Q=P$ check the level.

The second part consists of eight real tables with a natural division into two groups (Section~D.2). They contain time use in two years, normal electrocardiograms and those of patients with myocardial infarction, answers to two versions of questions about income, three psychological experiments, gamma-ray bursts recorded by two instruments and gut microbiomes of two countries. For $n$ from $25$ to $500$, we draw $n$ rows from each group, and for null data sets we split $2n$ rows of one group at random. The third part reproduces settings of \citet{zhou2023new} and \citet{cai2026mates} at $d\in\{200,500,1000\}$ (Section~D.2).

The reference tests compare observations by one kernel or distance, by several kernels or views, by a similarity graph or by the means (\cref{tab:test-main}). We run them with the default tuning parameters of their packages where such defaults exist (Section~D.1, which also describes GPK, xMMD and CQ). MMD-rank is the MMD on the normal scores of \cref{sec:views}, and FR, GET, WET and MaxET are versions of the edge-count test of \citet{friedman1979multivariate}. We add two classifier two-sample tests (C2ST), C2ST-TabPFNv2 and C2ST-TabPFN3.5, which fit the foundation models TabPFN v2 \citep{hollmann2025accurate} and TabPFN-3.5 \citep{jaeger2026tabpfn35} as classifiers on one half of the pooled sample and test on the other, the kernel likelihood ratio test (KLR) of \citet{santoro2025likelihood}, and on a random subset the deep-kernel MMD of \citet{liu2020learning}.

\begin{table}[!htb]
\centering
\caption{Power in the simulation study at $\alpha=0.05$, averaged within each type of change over the ranges of $d$ ($1$, $5$, $50$ and at least $200$) and then over the types, with equal weight. The largest power of a test in each column is in bold, that of a competing test underlined. The untrained statistic is defined in \cref{fig:dim}, and the oracle knows $P$ and $Q$. $^\dagger$Averaged over alternatives with $d\le500$ (C2ST-TabPFNv2) or $d<N-2$ (Hotelling's $T^2$).}\label{tab:test-main}
\spacingset{1}\footnotesize
\setlength{\tabcolsep}{2.5pt}
\renewcommand{\arraystretch}{1.05}
\begin{tabular*}{\textwidth}{@{\extracolsep{\fill}}l*{4}{c}@{\hspace{1em}}l*{4}{c}@{}}
\toprule
 & \multicolumn{2}{c}{Training types} & \multicolumn{2}{c}{Held-out types} & & \multicolumn{2}{c}{Training types} & \multicolumn{2}{c@{}}{Held-out types} \\
\cmidrule(lr){2-3}\cmidrule(lr){4-5}\cmidrule(lr){7-8}\cmidrule(l){9-10}
 & $\eta_{50}$ & $\eta_{80}$ & $\eta_{50}$ & $\eta_{80}$ & & $\eta_{50}$ & $\eta_{80}$ & $\eta_{50}$ & $\eta_{80}$ \\
\midrule
TWINS & \textbf{0.647} & \textbf{0.866} & \textbf{0.549} & \textbf{0.806} & Oracle & 0.930 & 0.983 & 0.957 & 0.993 \\
Untrained statistic & 0.337 & 0.566 & 0.319 & 0.604 & \multicolumn{5}{@{}l}{} \\
\midrule
\multicolumn{5}{@{}l}{\itshape Classifier} & \multicolumn{5}{@{}l}{\itshape Several kernels or views} \\
\enspace C2ST-TabPFNv2$^\dagger$ & 0.321 & 0.559 & 0.390 & 0.612 & \enspace MMDAgg & 0.275 & 0.538 & 0.272 & 0.584 \\
\enspace C2ST-TabPFN3.5 & \underline{0.357} & \underline{0.608} & \underline{0.408} & \underline{0.636} & \enspace MMD-FUSE & 0.233 & 0.468 & 0.212 & 0.444 \\
\multicolumn{5}{@{}l}{\itshape One kernel or distance} & \enspace MATES & 0.241 & 0.475 & 0.223 & 0.479 \\
\enspace MMD & 0.210 & 0.385 & 0.207 & 0.436 & \enspace KLR & 0.194 & 0.409 & 0.296 & 0.574 \\
\enspace MMD-rank & 0.274 & 0.486 & 0.230 & 0.470 & \multicolumn{5}{@{}l}{\itshape Similarity graph} \\
\enspace Energy & 0.186 & 0.329 & 0.209 & 0.404 & \enspace $k$NN count & 0.189 & 0.358 & 0.192 & 0.380 \\
\enspace Ball divergence & 0.170 & 0.287 & 0.199 & 0.385 & \enspace FR & 0.211 & 0.389 & 0.214 & 0.414 \\
\enspace GPK & 0.191 & 0.345 & 0.218 & 0.429 & \enspace GET & 0.183 & 0.366 & 0.180 & 0.388 \\
\enspace xMMD & 0.189 & 0.334 & 0.208 & 0.395 & \enspace WET & 0.216 & 0.404 & 0.228 & 0.456 \\
\multicolumn{5}{@{}l}{\itshape Means} & \enspace MaxET & 0.212 & 0.404 & 0.212 & 0.431 \\
\enspace Hotelling's $T^2$$^\dagger$ & 0.209 & 0.367 & 0.212 & 0.373 & \enspace Cross-match & 0.108 & 0.181 & 0.128 & 0.223 \\
\enspace CQ & 0.150 & 0.247 & 0.132 & 0.226 & \enspace RISE & 0.200 & 0.396 & 0.198 & 0.416 \\
\bottomrule
\end{tabular*}

\end{table}

We trained networks of two sizes, M and L (Section~B.4), on the same simulated tasks and chose the released network, of size L, on a separate validation set (Section~D.2). It has $V=4$ views, as many as MATES, and $8.5$ million parameters. All tests have level $\alpha=0.05$. Further results are in Section~D. Unless stated otherwise, we compute average powers as in \cref{tab:test-main} and pair differences by alternative (Section~D.1).

\subsection{Power Comparison}\label{sec:protocol-results}

\begin{figure}[!htb]
\centering
\includegraphics[width=\textwidth]{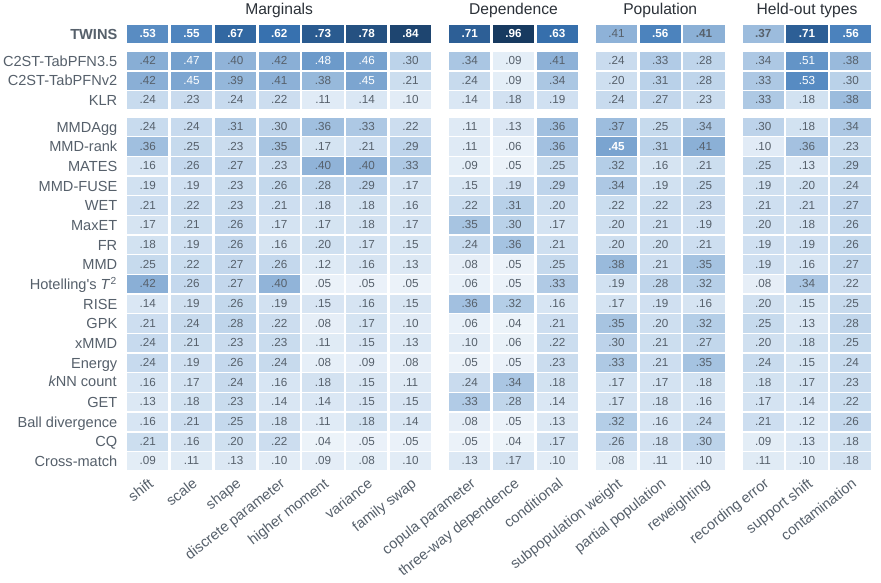}
\caption{Power at $\eta_{50}$ by type of change, averaged as in \cref{tab:test-main}. The types are defined in Section~C. The largest power per type is in bold, and the reference tests are ordered by mean. Hotelling's $T^2$ needs $d<N-2$.}\label{fig:types}
\end{figure}

TWINS keeps the level, with rejection rates of $0.051$ and $0.049$ on the null data sets of the training and the held-out types. The rates of the competing tests are at most $0.062$ (Section~D.2). TWINS has the highest power in every column of \cref{tab:test-main} (paired differences in Table~D.4). \Cref{fig:types} shows the power for each type of change. By construction, the best reference test has power of about one half on every alternative at $\eta_{50}$. However, which test this is changes with the type, because each test compares the observations in its own way. For example, Hotelling's $T^2$, which compares the means, is best for the shift but does not respond to changes that keep them. For the higher-moment and variance changes, the best one is MATES, whose views are powers of the coordinates. For the copula-parameter and three-way dependence changes, which keep every marginal, it is a test on a similarity graph.

TWINS responds to all of these changes, with power at least $0.37$ for every type in \cref{fig:types}. At $\eta_{50}$, it exceeds the strongest reference test by $0.37$ for the training types and still by $0.28$ for the held-out types, so its power is not limited to the changes used in training. For fourteen of the sixteen types, TWINS is at $\eta_{50}$ also more powerful than the best reference test for that type, chosen after the fact (Table~D.2). The two exceptions are the subpopulation weight and the reweighting. Under these changes, many coordinates change a little, so a single kernel on all coordinates is already a good comparison, and MMD-rank is equally good or slightly better. Even the best reference test for each single alternative has lower average power than TWINS at $\eta_{50}$, and similar power at $\eta_{80}$ (Section~D.2). TWINS also has the highest average power on the $1{,}031$ instances where no reference test reaches $0.5$.

\begin{figure}[!htb]
\centering
\includegraphics[width=\textwidth]{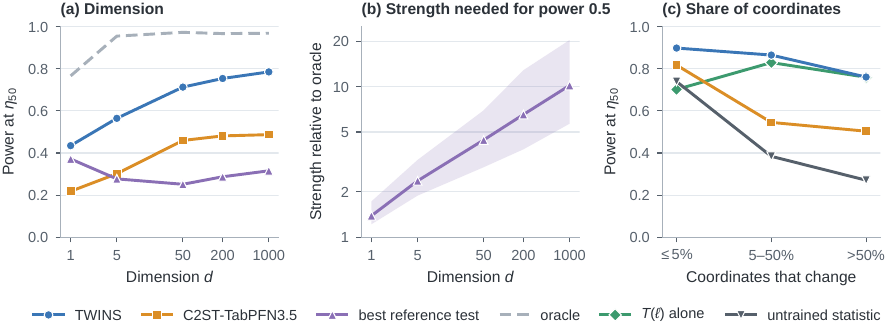}
\caption{Training types at $\eta_{50}$. (a) Power by dimension, with the best reference test chosen at each $d$. (b) $\eta_{50}$ divided by the strength at which the oracle has power $0.5$, median and quartiles. (c) Power by the share of coordinates that change, for changes of marginals at $d\ge50$. $T(\ell)$ alone uses no single coordinates, and the untrained statistic is \cref{eq:Tsel} with a Gaussian kernel on the normal scores as its only view, $w_0=1/2$ and $w_j=1/(2d)$.}\label{fig:dim}
\end{figure}

The advantage of TWINS over the reference tests is small at $d=1$ and large at $d\ge50$ (\cref{fig:dim}(a) and Table~D.3). In high dimension, the evidence can lie in a few coordinates or be spread thinly over many, and a comparison that is fixed in advance cannot adapt to both. As a result, the reference tests fall further behind the oracle as $d$ grows (\cref{fig:dim}(b)).

For changes of marginals at $d\ge50$, we can see which part of TWINS gives the lead (\cref{fig:dim}(c) and Table~D.9). When at most $5\%$ of the coordinates change, the global views dilute the evidence, and the selection of single coordinates in $T_{\mathrm{sel}}(\ell)$ raises the power from $0.70$ to $0.90$. When more coordinates change, the gain comes from the learned views.

To measure the effect of the learned views, we first compare TWINS with MATES, which combines the within-group sums of its views by the same quadratic form as $T(\ell)$ but uses four views that are fixed in advance. With the learned views, $T(\ell)$ alone has power $0.62$ at $\eta_{50}$ for the training types, against $0.24$ for MATES, and the ratio is similar for the held-out types (Tables~\ref{tab:test-main} and~D.6). The selection of single coordinates adds little on average, because it helps mainly where few coordinates change. Conversely, tests that use only the statistics $A_j(\ell)$ of single coordinates have about half of the power of TWINS. They miss the three-way dependence and copula-parameter changes, which keep every marginal (Section~D.3).

The views also adapt to the data at hand. The power falls clearly when each $t^{(v)}_{ij}$ depends only on its own cell and the weights and bandwidths are constant, and also when the averages of the network within columns are taken over a data set from another alternative, but hardly at all when this data set comes from the same one (Section~D.3). The untrained statistic, which combines the kernel of MMD-rank with the rank statistics of single coordinates, already has higher average power than every reference test (\cref{tab:test-main}). Training nearly doubles its power at $\eta_{50}$ for the training types, from $0.34$ to $0.65$, most of all for the three-way dependence, copula-parameter and higher-moment changes. The size of the network matters little, and one with a fifth of the parameters has nearly the same power (Table~D.7).

The two classifier tests with TabPFN, which was also trained on simulated tasks, have the highest average power among the competing tests. Nevertheless, TWINS has higher power than both for all sixteen types in \cref{fig:types}. One reason is that they test on only half of the pooled sample. The gap is widest for the three-way dependence change, the family swap and the copula-parameter change. TWINS also has much higher power than the deep-kernel MMD on a random subset of the alternatives with $d\ge2$. With about $0.2$ seconds per data set, it is faster than both classifier tests on the same type of GPU (Section~D.1).

\subsection{Real Data, Published Settings and Interpretation}\label{sec:protocol-real}

\begin{figure}[!htb]
\centering
\includegraphics[width=\textwidth]{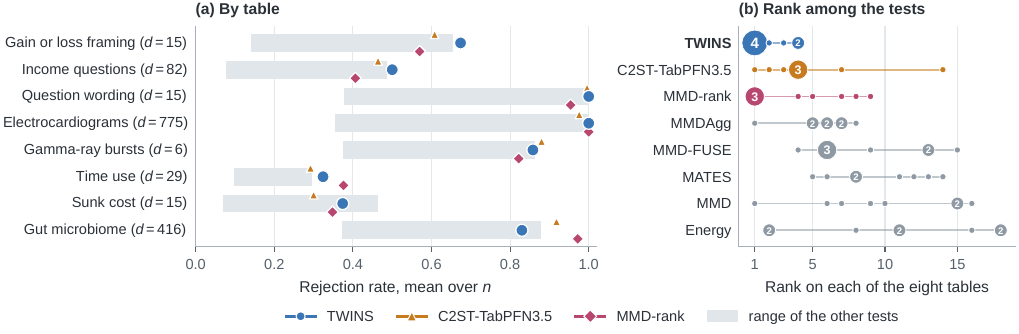}
\caption{The eight real tables. Hotelling's $T^2$ and C2ST-TabPFNv2 are included on the five and seven tables where they can be computed at every $n$. (a) Mean rejection rate over $n$. (b) Rank of this rate on each table, ties given the best rank, for the eight tests of lowest median rank among those computed on all tables. Dots are larger for more tables.}\label{fig:realtables}
\end{figure}

TWINS keeps the level on the real data, with $0.048$ of all null data sets rejected. Averaged over the tables and $n$, it has the highest rejection rate, $0.695$, followed by MMD-rank with $0.681$ and C2ST-TabPFN3.5 with $0.679$ (Table~D.5). On five of the eight tables, no reference test has a higher rate (\cref{fig:realtables}(a)). The two classifier tests reject more often than TWINS on the gamma-ray bursts and the gut microbiomes, and less often on the other tables. The best existing test changes from table to table. For example, C2ST-TabPFN3.5 ranks from first to fourteenth and MMD-rank from first to ninth, whereas TWINS has the best median rank and is never below fourth (\cref{fig:realtables}(b)).

We now analyse two data sets in full, from the $p$-value to the coordinates in which the groups differ, with $B=9{,}999$ relabellings and a random seed fixed in advance. The first shows how a small difference is located, and the second how the type of a difference is named. The first data set comes from a survey experiment. Income from some sources, such as interest, was thought to be under-reported in the Current Population Survey, so the questions about income were redesigned. In 2014, the households were assigned at random to the traditional or to the redesigned questions \citep{semega2015effects}. We ask whether the new questions change the answers and, if so, which ones. The data set has $d=82$ income variables for $m=n=250$ households with each version (Section~D.2).

\begin{figure}[!htb]
\centering
\begin{minipage}[b]{0.515\textwidth}
\centering
\captionof{table}{The two data sets analysed: $p$-values, in bold below $0.05$, and rejection rates, in bold if largest, over the $100$ data sets of the same size (income) and over $100$ subsamples with $25$ subjects per group (cerebrospinal fluid). MMDAgg reports only whether it rejects, KLR is run on $50$ of the income data sets, and a dash marks a test that cannot be computed.}\label{tab:examples}
\spacingset{1}\scriptsize\setlength{\tabcolsep}{3pt}\renewcommand{\arraystretch}{0.98}
\begin{tabular}[b]{@{}lcccc@{}}
\toprule
 & \multicolumn{2}{c}{Income} & \multicolumn{2}{c@{}}{Cerebrospinal fluid} \\
\cmidrule(lr){2-3}\cmidrule(l){4-5}
Test & $p$-value & Rate & $p$-value & Rate \\
\midrule
TWINS & \textbf{0.008} & \textbf{0.91} & \textbf{0.0001} & \textbf{0.89} \\
MMD-rank & 0.120 & 0.62 & \textbf{0.0001} & 0.64 \\
C2ST-TabPFN3.5 & \textbf{0.001} & 0.81 & \textbf{0.0001} & 0.83 \\
MMDAgg & $>0.05$ & 0.68 & $\mathbf{<0.05}$ & 0.64 \\
MATES & 0.720 & 0.39 & \textbf{0.0001} & 0.31 \\
MMD-FUSE & 0.395 & 0.35 & \textbf{0.0001} & 0.75 \\
MMD & 0.095 & 0.67 & \textbf{0.0001} & 0.64 \\
KLR & 0.230 & 0.60 & \textbf{0.002} & 0.73 \\
WET, FR & 0.245 & 0.38 & $\mathbf{<0.0001}$ & 0.69 \\
MaxET & 0.572 & 0.34 & $\mathbf{<0.0001}$ & 0.58 \\
xMMD & 0.361 & 0.50 & $\mathbf{<0.0001}$ & 0.60 \\
Energy & \textbf{0.043} & 0.70 & \textbf{0.0001} & 0.58 \\
GPK & 0.062 & 0.77 & \textbf{0.0001} & 0.50 \\
$k$NN count & 0.182 & 0.28 & \textbf{0.0001} & 0.70 \\
RISE & 0.691 & 0.24 & \textbf{0.0001} & 0.70 \\
GET & 0.748 & 0.24 & $\mathbf{<0.0001}$ & 0.51 \\
Ball divergence & 0.185 & 0.56 & \textbf{0.0001} & 0.22 \\
CQ & 0.079 & 0.53 & \textbf{0.0001} & 0.47 \\
Cross-match & 0.803 & 0.06 & \textbf{0.001} & 0.15 \\
C2ST-TabPFNv2 & \textbf{0.013} & 0.83 & \textbf{0.0001} & 0.77 \\
Hotelling's $T^2$ & \textbf{0.005} & 0.64 & \textbf{0.0001} & -- \\
\bottomrule
\end{tabular}

\end{minipage}\hfill
\begin{minipage}[b]{0.455\textwidth}
\centering
\includegraphics[width=\textwidth]{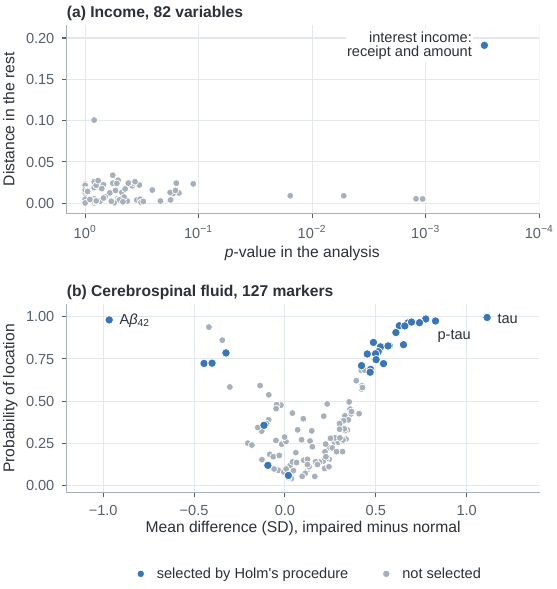}
\caption{Each point is a variable. (a) $p$-value of the per-coordinate test in the data set analysed, and Kolmogorov distance between the groups in the other households. (b) Difference of the means in pooled standard deviations (SD), and probability of a difference in location.}\label{fig:examples}
\end{minipage}
\end{figure}

TWINS rejects $H_0$ with $p=0.008$ (\cref{tab:examples}). Of the eighteen reference tests, only Hotelling's $T^2$ and the energy test also have a $p$-value below $0.05$, as do both classifier tests. Over the $100$ data sets of this size in the benchmark, TWINS has the highest rejection rate. The estimated difference index is $0.05$, with interval $[0.0004,0.18]$, so the overall difference is small. However, it can be located. The receipt of interest income has by far the largest probability of a marginal difference, and the per-coordinate tests with Holm's procedure at level $0.05$ select two of the $82$ variables, the receipt and the amount of interest income. In this sample, $48\%$ of the households report interest income under the traditional questions and $68\%$ under the redesigned ones. Because so few variables differ, the test with $T(\ell)$ alone has $p=0.14$, and the rejection is due to the selection among single coordinates.

We check this result on the other $64{,}343$ households, which were not used in the analysis. Among them, the receipt and the amount of interest income also have the largest Kolmogorov distance between the groups of all $82$ variables (\cref{fig:examples}(a)). The share of households with interest income is $45\%$ under the traditional and $64\%$ under the redesigned questions, and the mean amount is \$$1{,}318$ and \$$3{,}224$. This agrees with the design of the new questions, which ask separately about interest on retirement accounts and on other assets.

The second data set comes from a search of the cerebrospinal fluid for proteins that indicate Alzheimer's disease at an early stage \citep{craigschapiro2011multiplexed}. It contains $d=127$ markers for $m=242$ cognitively normal subjects and $n=91$ subjects with very mild or mild dementia (Section~D.2). TWINS rejects $H_0$ with $p=0.0001$, and all other tests reject as well, so the question is how the groups differ. A difference in location has probability $0.99$. The type set adds only monotone dependence, with probability $0.14$, and no other type has a probability above $0.02$. The estimated difference index is $0.78$, with interval $[0.52,0.95]$, so the markers of a subject explain more than half of the variance of the group label. On $100$ random subsamples with $25$ subjects per group, TWINS has the highest rejection rate, $0.89$, followed by the classifier tests with $0.83$ and $0.77$ (\cref{tab:examples}).

The probabilities of a difference in location also rank the markers (\cref{fig:examples}(b)). The established markers of the disease, tau, phosphorylated tau (p-tau) and amyloid $\beta_{42}$ (A$\beta_{42}$), rank first, fourth and third, although the network was trained on simulated data only. The per-coordinate tests with Holm's procedure select $29$ markers, among them these three. The means of tau and p-tau are higher in the impaired group, by $1.1$ and $0.8$ standard deviations, and that of A$\beta_{42}$ is lower by $1.0$, as is known for the disease.

RISE \citep{zhou2023new} and MATES \citep{cai2026mates} have the highest mean power of the reference tests in the settings of their own papers, $0.669$ and $0.771$, but only $0.061$ and $0.464$ in the settings of the other (Fig.~D.1). TWINS has higher mean power than all of them in both, $0.777$ and $0.839$, and than RISE and MATES at each dimension, whereas C2ST-TabPFN3.5 has $0.352$ and $0.051$ (Section~D.2). Most settings of \citet{cai2026mates} keep the marginal means and variances, and all reference tests except MATES reject at a rate near $\alpha$, as \citet{zhu2021interpoint} predict for the energy test and the MMD. The higher-moment change and the family swap used in training cover most of these marginals.

Finally, we evaluate the explanation on $10{,}000$ new tasks from the prior. The type probabilities have an expected calibration error of $0.026$ (Table~D.10 and Fig.~D.2(a)). With $\alpha_C=\alpha_\Delta=0.1$, the type set contains every type present in $0.90$ of the tasks that have one and in $0.94$ of the rejected ones, and the interval contains the index in $0.90$ of all and $0.93$ of the rejected tasks. The coordinate sets have a similar coverage (Section~D.4). The index head outperforms nearest-neighbour estimates (Fig.~D.2(c)).

The features of the test network make the explanation more accurate. For rejected tasks, the most probable type is present in $86\%$, against $77\%$ when the explanation network uses classical summaries only, and the coordinates are found more reliably (Fig.~D.2(b) and Table~D.10). In the three psychological experiments, only one of the $15$ variables differs by design. For $n\in\{100,250\}$, the most probable type is a marginal one in $450$ of $455$ rejections, and this variable has the largest probability of a marginal difference in $449$.

\section{Discussion}\label{sec:discussion}

TWINS learns from simulated tasks how to compare observations and adapts the comparison to the pooled sample without using the labels, so the whole sample remains available for the test. The permutation scheme controls the type I error for any $N$, $d$ and $P$. Training maximises the average power over the prior, here with $50\le N\le500$ and $d\le1000$. For larger sizes and further kinds of data, the network can be retrained with a wider prior.

Many other tests, for example for more than two samples or for independence, rest on a permutation or randomisation scheme and contain a component on which their validity does not depend. A test of independence permutes the pairing of two samples, and a network that reads them unpaired could return the matrices to be compared.

\section*{Supplementary Material}
Sections A to D, cited in the text, form a separate supplement, not included here.

\setlength{\bibsep}{0pt plus 1.5pt}
\begingroup\spacingset{1}
\bibliography{refs}
\par\endgroup

\end{document}